\documentclass[sigconf]{acmart}
\usepackage{array}
\AtBeginDocument{%
  }

\copyrightyear{2027}
\acmYear{2027}
\setcopyright{cc}
\setcctype{by}
\acmConference[CHI EA '27]{Proceedings of the Extended Abstracts of the 2027 CHI Conference on Human Factors in Computing Systems}{May 10--14, 2027}{Pittsburgh, PA, USA}
\acmBooktitle{Proceedings of the Extended Abstracts of the 2027 CHI Conference on Human Factors in Computing Systems (CHI EA '27), May 10--14, 2027, Pittsburgh, PA, USA}
\acmDOI{10.1145/3856832.3871945}
\acmISBN{979-8-4007-3073-3/2027/05}

\begin{document}

\title{Educators as Evaluators: Designing for Educator-Led Evaluation of GenAI in Education}

\author{Yujin Kim}
\email{yujinkim@cs.wisc.edu}
\orcid{0000-0003-0015-3886}
\affiliation{%
  \institution{University of Wisconsin-Madison}
  \city{Madison}
  \country{USA}
}

\author{Xinyi Lu}
\email{lwlxy@umich.edu}
\orcid{0000-0003-2610-6084}
\affiliation{
  \institution{University of Michigan}
  \city{Ann Arbor, Michigan}
  \country{USA}
}

\author{Yan Tao}
\email{yt589@cornell.edu}
\orcid{0000-0003-3550-5781}
\affiliation{
  \institution{Cornell University}
  \city{Ithaca}
  \country{USA}
}

\author{Zoe Kaputa}
\email{kaputa@stanford.edu}
\affiliation{
  \institution{Stanford University}
  \city{Stanford}
  \country{USA}
}

\author{Pragati Maheshwary}
\email{pmaheshwary@wisc.edu}
\affiliation{
  \institution{University of Wisconsin-Madison}
  \city{Madison}
  \country{USA}
}

\author{Chenyang Wang}
\email{chenyang.wang@epfl.ch}
\affiliation{
  \institution{EPFL}
  \city{Lausanne}
  \country{Switzerland}
}

\author{Kenneth Holstein}
\email{ken.holstein@epfl.ch}
\affiliation{
  \institution{EPFL}
  \city{Lausanne}
  \country{Switzerland}
}

\author{Hariharan Subramonyam}
\email{harihars@stanford.edu}
\affiliation{
  \institution{Stanford University}
  \city{Stanford, California}
  \country{USA}
}

\author{Luke Guerdan}
\email{luke.guerdan@duolingo.com}
\affiliation{
  \institution{Duolingo, Inc.}
  \city{New York City}
  \country{USA}
}

\author{Advait Sarkar}
\email{advait@microsoft.com}
\affiliation{
  \institution{Microsoft Research}
  \city{Cambridge}
  \country{United Kingdom}
}

\author{Xu Wang}
\email{xwanghci@umich.edu}
\affiliation{
  \institution{University of Michigan}
  \city{Ann Arbor, Michigan}
  \country{USA}
}

\author{Shamya Karumbaiah}
\email{shamya.karumbaiah@wisc.edu}
\affiliation{
  \institution{University of Wisconsin-Madison}
  \city{Madison}
  \country{USA}
}

\author{Devansh Saxena}
\email{devansh.saxena@wisc.edu}
\affiliation{
  \institution{University of Wisconsin-Madison}
  \city{Madison}
  \country{USA}
}

\renewcommand{\shortauthors}{Kim et al.}

\ccsdesc[500]{Human-centered computing~HCI design and evaluation methods}
\ccsdesc[500]{Computing methodologies~Artificial intelligence}

\begin{abstract}
 Generative AI (GenAI) is entering educators' work, and educators are increasingly expected to judge whether and how it should be used. However, educators are rarely supported in this evaluator role: existing guidance remains at the level of high-level principles, current evaluation practice centers on GenAI outputs, and the burden of evaluation falls on educators with little time. This workshop positions educators as evaluators whose situated judgment is central to responsible AI in education. Across two 90-minute sessions, we will bring together HCI researchers, learning scientists, EdTech practitioners, administrators, and educators to explore two questions: what and how educators should evaluate, starting from candidate criteria such as workflow fit, epistemic viability, contextual robustness, and agency; and how GenAI and educators' environments can be designed to make evaluation possible. The workshop will produce a map of educator-centered evaluation criteria, low-burden evaluation methods, and design concepts for evaluable GenAI and environments.
\end{abstract}

\keywords{Generative AI in Education, AI Evaluation, Educator Agency}


\maketitle

\section{Motivation}
Generative AI (GenAI) is rapidly entering educators' workflows, both through institutional-level purchasing and through educators' own adoption \cite{szili2026adopting,taheri2025factors}. It promises benefits such as reduced workload \cite{zhang2026classaid, varuvel2026shiksha}, personalized feedback to students \cite{lu2026ai}, and instructional materials adapted to context-specific needs \cite{ko2026toward}. However, it also carry risks beyond technical flaws in its outputs. For instance, GenAI can erode students' trust in their educators, and it can displace parts of educators' professional practice rather than relieve them \cite{adnin2025examining,dangol2026relief}. In this context, educators' ability to understand and evaluate GenAI is a prerequisite for meaningful decisions about how such technologies should be integrated into educational practice. As a result, educators are increasingly expected to judge whether and how they support educators' work and learning, align with pedagogical goals, and affect educators' professional practice.

National and international guidance has placed educators at the center of these judgments. For instance, the U.S. Department of Education's central recommendation is to keep humans in the loop, with educators retaining the agency to interpret GenAI outputs and decide on courses of action \cite{Miguel2023artificial}. In addition, UNESCO defines the ability to evaluate, select, and apply GenAI as a core educator competency \cite{miao2024aicft}. This asks educators to evaluate not only GenAI outputs but also how GenAI fits, reshapes, and interacts with the way educators plan, teach, and assess.

However, educators are rarely positioned or supported to take on this GenAI evaluator role, for three reasons. First, existing evaluation guidance offers little concrete direction \cite{demszky2026practitioner,kim2026empowering} for educators. For instance, frameworks for AI in education largely articulate high-level principles such as fairness and transparency \cite{yan2025systematic}. Such principles have been criticized for lacking methods to translate them into practice \cite{mittelstadt2019principles,morley2020initial}. Therefore, for educators, such high-level principles need to be broken down into concrete and actionable evaluation dimensions that they can apply in their own classrooms. Second, current GenAI evaluation practice in education fields still centers on direct AI outputs, which is insufficient for judging the tool’s suitability for educational practice. Educational technology providers focus primarily on harms that can be measured from GenAI output alone, while other harms that surface only within educators' work are less commonly considered, such as effects on students' learning and educators' autonomy \cite{harvey2025don}. Educators also find it difficult to judge outputs beyond their expertise \cite{kim2026empowering} and to understand how GenAI performance translates to their instructional practices \cite{tan2024more}. Educators therefore need dimensions and supports that allow them to assess GenAI using their own professional knowledge. Third, the burden of evaluation currently falls on individual educators. This is especially problematic because most educators already have little time to spare \cite{walshe2024doing,lau2026barriers}. Rather than relying on each educator's individual effort, GenAI tools and their surrounding environments need to share this burden.

Recent work has begun to address this problem. Studies show that educators already draw on their professional knowledge when evaluating GenAI. For instance, Kim et al. \cite{kim2026empowering} found that K-12 teachers judged GenAI outputs based on their classroom situation, such as students' developmental needs and classroom constraints. In addition, Ko et al. \cite{ko2026toward} observed that university instructors judged GenAI-based tools' appropriateness based on their beliefs about learning and their approaches to teaching. Emerging systems further show that educators' evaluation of GenAI can be supported by design, for example, by helping them review large volumes of LLM-generated feedback before it reaches students \cite{tang2025sphere, lu2025exploring}, or by supporting educator-driven contextual evaluation of language models \cite{karumbaiah2025aibat}. However, these efforts remain fragmented, and most existing support targets the review of individual outputs. We still lack a shared understanding of \emph{what} educators should evaluate beyond generic responsible AI criteria, \emph{how} they can do so within limited time, and \emph{how} GenAI tools and environments can be designed to support such GenAI evaluation.

This motivates two questions that anchor our workshop: \textbf{(1) What and how educators should evaluate.} Beyond generic criteria, which dimensions matter when GenAI enters a classroom? As a scaffold for discussion, we propose several candidate criteria that follow from the challenges above, such as workflow fit, epistemic viability, and contextual robustness. We also ask which evaluation methods are feasible given educators' limited time. \textbf{(2) Designing for evaluability.} Rather than placing the full burden of evaluation on individual educators, how can GenAI and the sociotechnical environment be designed to make educator-led evaluation possible? This includes making GenAI's effects on educators' roles visible, and ways to surface the competing priorities of students, parents, administrators, and vendors so that educators can weigh them in their judgments.

These questions are timely, as GenAI is reaching classrooms faster than shared practices for evaluating it. Addressing them requires connecting diverse expertise and perspectives across the CHI community, including insights into pedagogical goals and classroom constraints, feasible methods for end-user evaluation in educational contexts, and design approaches for supporting informed judgment in human-AI interactions. CHI brings the design, evaluation, and participatory methods these questions require, and offers a venue to develop them together with fellow educators who make these judgments in practice. Our workshop positions educators not only as users of GenAI but as evaluators whose situated judgment is central to responsible AI in education. By bringing together HCI researchers, learning scientists, EdTech developers, and educators, we aim to produce a map of educator-centered evaluation criteria, a set of low-burden evaluation methods, and design concepts for evaluable GenAI and the sociotechnical environment.

\section{Workshop Themes}

\subsection{Theme 1: How Educators Should Evaluate GenAI}
We will examine how educators can draw on their professional knowledge to judge GenAI’s suitability for teaching and learning. Four candidate criteria will scaffold discussion: \textbf{workflow fit} ("How does this change my planning, teaching, and assessment work?"); \textbf{epistemic viability} ("Can I verify its outputs, and do its explanations support the disciplinary reasoning I teach?"); \textbf{contextual robustness} ("Does it suit my students’ developmental needs and classroom constraints?"); and \textbf{agency} ("Which tasks and decisions remain mine, and how is my role changing?"). We will invite participants to revise, extend, and challenge these criteria using their classroom experiences.

We will connect each criterion to evidence, evaluation methods, and decisions about adoption or continued use. For example, evaluating generated feedback might involve checking its alignment with an assignment rubric, documenting the revisions an educator makes, or examining how students respond. Which judgments can educators make during routine preparation, and which require additional expertise or sustained classroom observation? We will explore when evaluation is most useful, the demands different methods place on educators, and what each method leaves unresolved. This discussion will identify opportunities for low-burden evaluation alongside longer-term investigation.


\subsection{Theme 2: Designing for Evaluability}
We will examine how GenAI tools and their surrounding sociotechnical environments can make the evidence and resources needed for evaluation accessible to educators. \textbf{At the technical level}, we will explore interfaces that help educators compare outputs with instructional materials, examine patterns across examples, and document corrections. For example, a feedback-generation tool could display comments alongside assignment criteria and record the revisions educators make. What information would help educators assess pedagogical alignment, contextual suitability, and the work required to use the tool?

\textbf{At the sociotechnical level}, we will consider peer communities, shared evaluation resources, and institutional support for judgments educators cannot make alone. Who should provide evidence, who should interpret it, and who can act on identified concerns? How can the priorities of students, parents, administrators, and vendors inform evaluation while supporting educators’ professional judgment? Across both levels, we will examine the time and coordination each approach requires, how responsibilities are distributed, and how evaluation findings can inform meaningful changes.


\section{Workshop Activities}
We will hold two 90-minute sessions, working in mixed groups of four to five with organizer facilitation. Using the shared Miro board, we will connect evaluation criteria and methods from Session 1 to tool and environment designs in Session 2. See table \ref{tab:schedule} for the full schedule.

\subsection{Session 1: What and How Educators Should Evaluate.} 
We will open with a moderated panel of three to four stakeholders (20 minutes), asking each to describe an evaluation decision, the evidence available, and an unresolved difficulty. In Criteria Development (Activity 1; 25 minutes), each group will select a case from participant submissions or the panel and use the prepared criteria cards to identify, revise, or add relevant criteria. For each criterion, we will write an educator-facing question and identify evidence that could inform a judgment. In Method Ideation (Activity 2; 35 minutes), each group will develop two criteria–method pairs. Using a common template, we will specify the evaluation procedure, evidence needed, estimated time and expertise, timing before adoption or during use, and the decision it informs. For example, a feedback-generation case could combine rubric-based review with a record of required edits, while identifying additional evidence needed to understand students’ learning. We will distinguish low-burden checks from sustained evaluation and document limitations. During the final 10 minutes, we will cluster related criteria and methods, retaining context-specific differences and evidence gaps for the Session 2. \textbf{Expected Outputs}: An educator-centered criteria map and candidate evaluation methods annotated with their requirements and limitations.


\subsection{Session 2: Designing for Evaluability.} 
Following a five-minute recap, each group will apply selected criteria–method pairs to a prepared scenario: feedback generation, lesson planning, or learning analytics. In Designing Evaluable GenAI (Activity 3; 30 minutes), we will sketch an interface and annotate where educators obtain evidence, make judgments, and act on concerns. For example, a feedback tool might support reviewing comments against a rubric and tracking recurring corrections. Each sketch will identify which evaluation needs it addresses and which remain unsupported.
In Designing Supportive Environments (Activity 4; 30 minutes), we will map who contributes evidence, who interprets it, and who responds to findings. We will specify supports such as shared examples, peer discussion, or allocated evaluation time, including where input from students or other stakeholders is needed. We will then walk through a practical constraint—for example, an educator cannot verify an output or lacks time for repeated checks—and revise the proposed tool and support arrangements.
During the final 25 minutes, groups will give two-minute reports and exchange feedback on evidence needs, workload, and educator agency. We will close by documenting revisions, unresolved questions, and opportunities for further research. \textbf{Expected Outputs}: Linked tool and environment design concepts, annotated with evaluation methods, responsibilities, resource needs, and trade-offs.

\begin{table}[h]
\small
\caption{Proposed workshop schedule.}
\label{tab:schedule}
\begin{tabular}{>{\centering\arraybackslash}m{0.12\columnwidth}
                >{\centering\arraybackslash}m{0.58\columnwidth}}
\toprule
\textbf{Time} & \textbf{Activity} \\
\midrule
\multicolumn{2}{l}{\textbf{Session 1: What and How Educators Should Evaluate}} \\
20 min & Keynote Panel and Q\&A \\
25 min & Activity 1: Criteria Development \\
35 min & Activity 2: Method Ideation \\
10 min & Reflections for the Next Session \\
\midrule
\multicolumn{2}{l}{\textbf{Session 2: Designing for Evaluability}} \\
5 min  & Recap of Session 1 Outputs \\
30 min & Activity 3: Designing Evaluable AIs \\
30 min & Activity 4: Designing Supportive Environments \\
25 min & Group Report and Feedbacks \\
\bottomrule
\end{tabular}
\end{table}


\section{Call for Participation}
As GenAI enters classrooms, how can educators judge whether and how GenAI should be used in their work, and how can GenAI and their environments be designed to support such judgment? This CHI workshop invites researchers, EdTech practitioners, administrators, and especially educators to explore these questions in two 90-minute sessions. In the first session, participants will articulate what educators should evaluate, starting from candidate criteria such as workflow fit, epistemic viability, contextual robustness, and agency, and which evaluation methods can fit their limited time and resources. In the second, they will design GenAI and environments that make such evaluation possible. We invite 1-page statements, in any format, on research, design work, or first-hand experiences of evaluating GenAI in education. Please send a statement describing your context to educatoraievaluation@gmail.com by April 1, 2027 (AoE). We expect to host 20--30 participants. Three organizers will review each submission, and at least six organizers will attend the workshop. All workshop activities and contributions will be published on the workshop website and disseminated through blog posts and a shared Miro Board, serving as a living repository of participant-generated insights. Further information is available at https://sites.google.com/view/educatoraievaluation2027.

\section{Organizers' Bio}
\textbf{Yujin Kim} is a PhD student in the Department of Computer Sciences at the University of Wisconsin-Madison. She researches and develops tools that facilitate communication between AI and human workers, especially focusing on educators. Her recent studies span teachers' AI role design \cite{kim2026empowering}, breakdown recovery in classroom settings \cite{yin2026ai} and visual communication of educational information via embodied AI systems \cite{kim2026speaking}.

\textbf{Xinyi Lu} is a PhD candidate in Computer Science and Engineering at the University of Michigan. She researches human-AI collaboration that supports educators' teaching workflows while preserving their agency. Her recent work explores AI pipelines aligned with educators' cognitive processes \cite{lu2025exploring, lu2023readingquizmaker}, AI-assisted refinement of instructional materials \cite{lu2024generative}, and how AI-mediated feedback shapes learning and teaching \cite{lu2026ai}.

\textbf{Yan Tao} is a PhD candidate in Information Science at Cornell University. Her research explores the opportunities and risks of AI in education, and how educators perceive, use, and guide students’ engagement with AI. She has studied how teachers perceive AI in education across cultural contexts, how LLMs represent cross-national differences in these perceptions~\cite{tao2026teachers}, and the broader cultural alignment and biases of LLMs~\cite{tao2024cultural}.

\textbf{Zoe Kaputa} is a PhD student in the Department of Computer Science at Stanford University. Her research explores the integration of AI into the design process and  how to educate designers on integrating AI into their design process. She works on creating workflow-aligned tools that educators and course designers can use to create personalized course materials~\cite{kaputa2026simstep}.

\textbf{Pragati Maheshwary} is a PhD student in the Learning Sciences area within the Department of Educational Psychology. Pragati aims to bridge the gap in educational experiences for students by combining psychology, human-computer interaction, and user experience research. Her current research focuses on using educational/game-based approaches to teach AI literacy and evaluating LLM applications for accessible learning \cite{maheshwary2026clue,maheshwary2026llm,maheshwary2025case}.

\textbf{Chenyang Wang} is a Postdoctoral Researcher in EPFL's School of Computer and Communication Sciences. Bridging HCI and the Learning Sciences, he designs human-centered AI systems that support students' learning and thinking. His recent work includes AI teachable agents for learning through explanation~\cite{wang2026turning}, AI agents fostering argumentation~\cite{wang2026arguemate,brender2026arguing}, and social robots for learning and behavioral change~\cite{wang2025child,tozadore2022game}.

\textbf{Ken Holstein} is an Assistant Professor in EPFL's School of Computer and Communication Sciences. His research examines how AI systems can bring out the best of human expertise in real-world decision-making, design, and collaboration. He has studied how educators can meaningfully co-design and evaluate AI systems that augment their work~\cite{holstein2019co,holsteinalevencomplementarity,kawakami2026ai,kawakami2026want}. Ken has previously co-organized numerous workshops on related topics at ACM CHI, CSCW, and FAccT.

\textbf{Hari Subramonyam} is an Assistant Professor (Research) at the Stanford Graduate School of Education and a core faculty member of Stanford HCI. Working at the intersection of HCI and the Learning Sciences, he investigates how AI can augment human learning~\cite{subramonyam2020texsketch,siddiqui2025script,siddiqui2026teaching,kaputa2026simstep}. His recent work addresses cognitively informed design, co-design with learners and educators, special education, and the development of transformative AI-enabled learning experiences~\cite{tan2024more,tan2024seat}. 

\textbf{Luke Guerdan} is an AI Research Engineer at Duolingo, where he advances evaluation science and infrastructure for AI-enabled learning features. He received his Ph.D. from the Human--Computer Interaction Institute at Carnegie Mellon University in 2026. His research builds statistical foundations for rigorous AI evaluation and tools that help cross-functional teams put evaluation into practice \citep{guerdan2023ground, guerdan2025measurement, guerdan2023counterfactual}.

\textbf{Advait Sarkar} is a senior researcher at Microsoft Research, an affiliate lecturer at the University of Cambridge, and an honorary lecturer at University College London. He studies the impact of generative AI on knowledge work and culture, and develops tools to protect and augment human cognition \cite{sarkar2026s,lee2025impact,zhou2024creating}.

\textbf{Xu Wang} is an Assistant Professor in Computer Science and Engineering at the University of Michigan. Xu develops and advances techniques for creating intelligent tutoring systems to enable scalable expertise sharing and more efficient skill development for novice learners. Her work advances new approaches to knowledge representation by identifying knowledge boundaries and introducing cognitively aligned interfaces \cite{lu2023readingquizmaker, lu2025exploring, lu2024generative, lu2026ai, chen2025more}.

\textbf{Shamya Karumbaiah} is an Assistant Professor in the Department of Educational Psychology at the University of Wisconsin-Madison. She studies human-centered AI for teaching and learning with the aim of augmenting human intelligence. Her current research focuses on constructing a scientific and critical understanding of equitable and responsible use of AI in classrooms \cite{yin2025responsible,guha2025teacher,karumbaiah2025prompt}.

\textbf{Devansh Saxena} is an Assistant Professor in the College of Computing and AI at the University of Wisconsin-Madison. He examines how human-AI interaction unfolds in the public sector, shaped by organizational constraints, professional norms, and algorithmic decision-making. His recent research addresses anticipating algorithmic harms \cite{saxena2025ai}, designing collaborative sensemaking AI tools \cite{saxena2026metrics}, and the promises and perils of LLMs for public services \cite{moon2026promises}.

\bibliography{ref}

@inproceedings{saxena2026metrics,
  title={When Metrics Mislead: Parents’ Lived Realities in the Public Safety Net},
  author={Saxena, Devansh and Radey, Melissa and Mcwey, Lenore},
  booktitle={Proceedings of the 2026 CHI Conference on Human Factors in Computing Systems},
  pages={1--18},
  year={2026}
}

@article{chen2025more,
  title={More ai assistance reduces cognitive engagement: Examining the ai assistance dilemma in ai-supported note-taking},
  author={Chen, Xinyue and Ruan, Kunlin and Ju, Kexin Phyllis and Yap, Nathan and Wang, Xu},
  journal={Proceedings of the ACM on Human-Computer Interaction},
  volume={9},
  number={7},
  pages={1--29},
  year={2025},
  publisher={ACM New York, NY, USA}
}

@inproceedings{kaputa2026simstep,
  title={SimStep: Human-in-the-Loop Authoring of Interactive Educational Simulations Through Task-Level Abstractions},
  author={Kaputa, Zoe and Rajaram, Anika and Feliciano, Vryan and Lyu, Zhuoyue and Agrawala, Maneesh and Subramonyam, Hariharan},
  booktitle={Proceedings of the 2026 CHI Conference on Human Factors in Computing Systems},
  pages={1--34},
  year={2026}
}

@article{szili2026adopting,
  title={Adopting Artificial Intelligence in Schools: Opportunities and Challenges in the Diffusion of a Commercial Large Language Model Across a Teaching Population},
  author={Szili, Adriana and Phillips, Michael},
  journal={Computers in the Schools},
  pages={1--20},
  year={2026},
  publisher={Taylor \& Francis}
}

@article{taheri2025factors,
  title={Factors influencing educators' AI adoption: A grounded meta-analysis review},
  author={Taheri, Rana and Nazemi, Neda and Pennington, Sarah E and Clark, Jason A and Dadgostari, Faraz},
  journal={Computers and Education: Artificial Intelligence},
  pages={100464},
  year={2025},
  publisher={Elsevier}
}

@article{holsteinalevencomplementarity,
author = {Holstein, Kenneth and Aleven, Vincent},
title = {Designing for human–AI complementarity in K-12 education},
journal = {AI Magazine},
volume = {43},
number = {2},
pages = {239-248},
doi = {https://doi.org/10.1002/aaai.12058},
url = {https://onlinelibrary.wiley.com/doi/abs/10.1002/aaai.12058},
eprint = {https://onlinelibrary.wiley.com/doi/pdf/10.1002/aaai.12058},
year = {2022}
}

@article{holstein2019co,
  title={Co-designing a real-time classroom orchestration tool to support teacher-AI complementarity.},
  author={Holstein, Kenneth and McLaren, Bruce M and Aleven, Vincent},
  journal={Grantee Submission},
  year={2019},
  publisher={ERIC}
}

@article{kawakami2026ai,
  title={AI failure loops in devalued work: The confluence of overconfidence in AI and underconfidence in worker expertise},
  author={Kawakami, Anna and Taylor, Jordan and Fox, Sarah and Zhu, Haiyi and Holstein, Kenneth},
  journal={Big Data \& Society},
  volume={13},
  number={1},
  pages={20539517261424164},
  year={2026},
  publisher={SAGE Publications Sage UK: London, England}
}

@article{kawakami2026want,
  title={"I want to be pushed, I want to grow": Enabling social workers to design evaluations of LLM augmentation in their work},
  author={Kawakami, Anna and Zhao, Chloe Qianhui and Shelby, Renee and Diaz, Fernando and Zhu, Haiyi and Holstein, Kenneth},
  journal={arXiv preprint arXiv:2608.22459},
  year={2026}
}

@inproceedings{lu2026ai,
  title={AI-Mediated Feedback Improves Student Revisions: A Randomized Trial with FeedbackWriter in a Large Undergraduate Course},
  author={Lu, Xinyi and Phyllis Ju, Kexin and Dudley, Mitchell and Sano, Larissa and Wang, Xu},
  booktitle={Proceedings of the 2026 CHI Conference on Human Factors in Computing Systems},
  pages={1--26},
  year={2026}
}

@inproceedings{dangol2026relief,
  title={Relief or displacement? How teachers are negotiating generative AI's role in their professional practice},
  author={Dangol, Aayushi and Kotiyal, Smriti and Wolfe, Robert and Bowers, Alex J and Vigil, Antonio and Yip, Jason and Kientz, Julie A and Shahid, Suleman and Yeh, Tom and Cho, Vincent and others},
  booktitle={Proceedings of the 2026 CHI Conference on Human Factors in Computing Systems},
  pages={1--21},
  year={2026}
}

@inproceedings{zhang2026classaid,
  title={ClassAid: A Real-time Instructor-AI-Student Orchestration System for Classroom Programming Activities},
  author={Zhang, Gefei and Sun, Guodao and Xia, Meng and Liang, Ronghua},
  booktitle={Proceedings of the 2026 CHI Conference on Human Factors in Computing Systems},
  pages={1--27},
  year={2026}
}

@inproceedings{ko2026toward,
  title={Toward scalable and responsible integration of course-specific AI tutors: instructor experiences with a campus-wide platform},
  author={Ko, Eunhye Grace and Lee, Hakeoung Hannah and Singh, Anjali and Boddy, Lily and Ford, Kasey and Huff Jr, Earl W},
  booktitle={Proceedings of the 2026 CHI Conference on Human Factors in Computing Systems},
  pages={1--17},
  year={2026}
}

@inproceedings{adnin2025examining,
  title={Examining student and teacher perspectives on undisclosed use of generative AI in academic work},
  author={Adnin, Rudaiba and Pandkar, Atharva and Yao, Bingsheng and Wang, Dakuo and Das, Maitraye},
  booktitle={Proceedings of the 2025 CHI Conference on Human Factors in Computing Systems},
  pages={1--17},
  year={2025}
}

@report{Miguel2023artificial,
  author      = {{U.S. Department of Education, Office of Educational Technology}},
  title       = {Artificial Intelligence and the Future of Teaching and Learning: Insights and Recommendations},
  institution = {U.S. Department of Education},
  address     = {Washington, DC},
  year        = {2023},
  url         = {https://files.eric.ed.gov/fulltext/ED631097.pdf}
}

@book{miao2024aicft,
  author    = {Miao, Fengchun and Cukurova, Mutlu},
  title     = {AI Competency Framework for Teachers},
  publisher = {UNESCO},
  year      = {2024},
  isbn      = {978-92-3-100707-1},
  doi       = {10.54675/ZJTE2084},
  url       = {https://doi.org/10.54675/ZJTE2084}
}

@article{demszky2026practitioner,
  title={Practitioner Voices Summit: How Teachers Evaluate AI Tools through Deliberative Sensemaking. EdWorkingPaper No. 26-1466.},
  author={Demszky, Dorottya and Mah, Christopher and Higgins, Helen},
  journal={Annenberg Institute for School Reform at Brown University},
  year={2026},
  publisher={ERIC}
}

@inproceedings{kim2026empowering,
  title={Empowering Teachers to Design AI Roles for Work: An Empirical Study of Teachers' AI Role Design Practices},
  author={Kim, Yujin and Yin, Yaxuan and Karumbaiah, Shamya and Saxena, Devansh},
  booktitle={Proceedings of the 5th Annual Symposium on Human-Computer Interaction for Work},
  pages={1--19},
  year={2026}
}

@article{mittelstadt2019principles,
  title={Principles alone cannot guarantee ethical AI},
  author={Mittelstadt, Brent},
  journal={Nature machine intelligence},
  volume={1},
  number={11},
  pages={501--507},
  year={2019},
  publisher={Nature Publishing Group UK London}
}

@inproceedings{lau2026barriers,
  title={Barriers that Programming Instructors Face While Performing Emergency Pedagogical Design to Shape Student-AI Interactions with Generative AI Tools},
  author={Lau, Sam and Boroojeni, Kianoosh and Keeling, Harry and Marroquin, Jenn},
  booktitle={Proceedings of the 2026 CHI Conference on Human Factors in Computing Systems},
  pages={1--15},
  year={2026}
}

@article{walshe2024doing,
  title={Doing research with busy people: Enacting rapid walking methodologies with teachers in a primary school},
  author={Walshe, Rachael and Law, L},
  journal={Cities},
  volume={145},
  pages={104707},
  year={2024},
  publisher={Elsevier}
}

@inproceedings{kim2026speaking,
  title={Speaking with Screens: Design Space and Guidelines for Informational Robot Screens},
  author={Kim, Yujin and Lee, Christine P and Mutlu, Bilge},
  booktitle={Proceedings of the 21st ACM/IEEE International Conference on Human-Robot Interaction},
  pages={385--394},
  year={2026}
}

@inproceedings{yin2025responsible,
  title={Responsible AI in education: understanding teachers’ priorities and contextual challenges},
  author={Yin, Yaxuan and Karumbaiah, Shamya and Acquaye, Shona},
  booktitle={Proceedings of the 2025 ACM Conference on fairness, accountability, and transparency},
  pages={2705--2727},
  year={2025}
}

@inproceedings{karumbaiah2025prompt,
  title={Prompt vs. supervise: A case of using language models to assess students’ science explanations},
  author={Karumbaiah, Shamya and Ganesh, Ananya and Yang, Shanglin and Tseng, Nora},
  booktitle={European Conference on Technology Enhanced Learning},
  pages={244--258},
  year={2025},
  organization={Springer}
}

@inproceedings{maheshwary2026clue,
  title={CLUE-AI: A Collaborative Game-Based Learning Approach to Promote C ritical L iteracy for U ncovering E rrors in AI},
  author={Maheshwary, Pragati and Karumbaiah, Shamya and Maravi, Anurag and Haiman, Aditi},
  booktitle={International Conference on Artificial Intelligence in Education},
  pages={459--468},
  year={2026},
  organization={Springer}
}

@inproceedings{maheshwary2026llm,
  title={LLM-Generated Stories for Students with Significant Cognitive Disabilities: Promise, Gaps, and Evaluation Framework},
  author={Maheshwary, Pragati and Ganesh, Ananya and Karumbaiah, Shamya},
  booktitle={Proceedings of the Joint Workshop on Readability and Text Simplification (READIxTSAR)@ LREC},
  volume={2026},
  pages={130--141},
  year={2026}
}

@inproceedings{moon2026promises,
  title={The promises and perils of using llms for effective public services},
  author={Moon, Erina Seh-Young and Tamura, Matthew and Zhai, Angelina and Habib, Nuzaira and Shirazi, Behnaz and Kassam, Altaf and Saxena, Devansh and Guha, Shion},
  booktitle={Proceedings of the 2026 CHI Conference on Human Factors in Computing Systems},
  pages={1--21},
  year={2026}
}

@inproceedings{saxena2025ai,
  title={AI mismatches: Identifying potential algorithmic harms before AI development},
  author={Saxena, Devansh and Jung, Ji-Youn and Forlizzi, Jodi and Holstein, Kenneth and Zimmerman, John},
  booktitle={Proceedings of the 2025 CHI Conference on Human Factors in Computing Systems},
  pages={1--23},
  year={2025}
}

@inproceedings{maheshwary2025case,
  title={Case 429: a murder mystery game for teaching bias in generative AI},
  author={Maheshwary, Pragati and Haiman, Aditi and Brown, Emma and Sangekar, Aarnav and Wang, Canwen},
  booktitle={Companion proceedings of the annual symposium on computer-human interaction in play},
  pages={316--321},
  year={2025}
}

@inproceedings{guha2025teacher,
  title={Teacher perceptions on AI support for bi/multilingual learners: superpowers and constraints},
  author={Guha, Alina and Karumbaiah, Shamya and Baeza, Cynthia and Castro, Mariana and White, Kiyo and Roman, Diego},
  booktitle={International Conference on Artificial Intelligence in Education},
  pages={85--91},
  year={2025},
  organization={Springer}
}

@article{guerdan2025measurement,
  title={Measurement as bricolage: examining how data scientists construct target variables for predictive modeling tasks},
  author={Guerdan, Luke and Saxena, Devansh and Chancellor, Stevie and Wu, Zhiwei Steven and Holstein, Kenneth},
  journal={Proceedings of the ACM on Human-Computer Interaction},
  volume={9},
  number={7},
  pages={1--37},
  year={2025},
  publisher={ACM New York, NY, USA}
}

@inproceedings{lu2025exploring,
  title={Exploring LLM-generated feedback for economics essays: how teaching assistants evaluate and envision its use},
  author={Lu, Xinyi and Mahesh, Aditya and Shen, Zejia and Dudley, Mitchell and Sano, Larissa and Wang, Xu},
  booktitle={International Conference on Artificial Intelligence in Education},
  pages={392--406},
  year={2025},
  organization={Springer}
}

@inproceedings{tan2024more,
  title={More than model documentation: uncovering teachers' bespoke information needs for informed classroom integration of ChatGPT},
  author={Tan, Mei and Subramonyam, Hari},
  booktitle={Proceedings of the 2024 CHI Conference on Human Factors in Computing Systems},
  pages={1--19},
  year={2024}
}

@inproceedings{lu2023readingquizmaker,
  title={ReadingQuizMaker: a human-NLP collaborative system that supports instructors to design high-quality reading quiz questions},
  author={Lu, Xinyi and Fan, Simin and Houghton, Jessica and Wang, Lu and Wang, Xu},
  booktitle={Proceedings of the 2023 CHI Conference on Human Factors in Computing Systems},
  pages={1--18},
  year={2023}
}

@inproceedings{lu2024generative,
  title={Generative students: Using llm-simulated student profiles to support question item evaluation},
  author={Lu, Xinyi and Wang, Xu},
  booktitle={Proceedings of the Eleventh ACM conference on learning@ Scale},
  pages={16--27},
  year={2024}
}

@inproceedings{yin2026ai,
  title={When AI Breaks, Teachers Repair: Pedagogical Repair Work in Situated Classroom Practice},
  author={Yin, Yaxuan and Karumbaiah, Shamya and Kim, Yujin and Saxena, Devansh},
  booktitle={The 2026 ACM Conference on Fairness, Accountability, and Transparency},
  pages={2206--2224},
  year={2026}
}

@inproceedings{harvey2025don,
  title={" Don't Forget the Teachers": Towards an Educator-Centered Understanding of Harms from Large Language Models in Education},
  author={Harvey, Emma and Koenecke, Allison and Kizilcec, Rene F},
  booktitle={Proceedings of the 2025 CHI Conference on Human Factors in Computing Systems},
  pages={1--19},
  year={2025}
}

@article{morley2020initial,
  title={From What to How: An Initial Review of Publicly Available AI Ethics Tools, Methods and Research to Translate Principles into Practices: J. Morley et al.},
  author={Morley, Jessica and Floridi, Luciano and Kinsey, Libby and Elhalal, Anat},
  journal={Science and engineering ethics},
  volume={26},
  number={4},
  pages={2141--2168},
  year={2020},
  publisher={Springer}
}

@article{yan2025systematic,
  title={A systematic review of AI ethics in education: Challenges, policy gaps, and future directions},
  author={Yan, Yuyang and Liu, Hui and Chau, Toby},
  journal={Journal of Global Information Management (JGIM)},
  volume={33},
  number={1},
  pages={1--50},
  year={2025},
  publisher={IGI Global Scientific Publishing}
}

@inproceedings{zhou2024creating,
  title={Creating an authoring tool for k-12 teachers to design ml-supported scientific inquiry learning},
  author={Zhou, Xiaofei and Tang, Jingwan and Lyu, Hanjia and Liu, Xinyi and Zhang, Zhenhao and Qin, Lichen and Au, Fiona and Sarkar, Advait and Bai, Zhen},
  booktitle={Extended Abstracts of the CHI Conference on Human Factors in Computing Systems},
  pages={1--7},
  year={2024}
}

@inproceedings{lee2025impact,
  title={The impact of generative AI on critical thinking: Self-reported reductions in cognitive effort and confidence effects from a survey of knowledge workers},
  author={Lee, Hao-Ping and Sarkar, Advait and Tankelevitch, Lev and Drosos, Ian and Rintel, Sean and Banks, Richard and Wilson, Nicholas},
  booktitle={Proceedings of the 2025 CHI conference on human factors in computing systems},
  pages={1--22},
  year={2025}
}

@inproceedings{sarkar2026s,
  title={It’s Time to Think About Time: Artificial Intelligence, the Speed of Organisational Culture, and the Social Acceleration of Knowledge Work},
  author={Sarkar, Advait},
  booktitle={39th International BCS Human-Computer Interaction Conference 2026},
  pages={569--577},
  year={2026},
  organization={BCS Learning \& Development}
}

@inproceedings{tang2025sphere,
  title={Sphere: Supporting personalized feedback at scale in programming classrooms with structured review of generative ai outputs},
  author={Tang, Xiaohang and Wong, Sam and Huynh, Marcus and He, Zicheng and Yang, Yalong and Chen, Yan},
  booktitle={Proceedings of the Extended Abstracts of the CHI Conference on Human Factors in Computing Systems},
  pages={1--17},
  year={2025}
}

@inproceedings{karumbaiah2025aibat,
  title={AIBAT: AI behavior analysis tool for teacher-driven contextual evaluation of language models in education},
  author={Karumbaiah, Shamya and Yin, Yaxuan and Bharadwaj, Aayush},
  booktitle={International Conference on Artificial Intelligence in Education},
  pages={63--76},
  year={2025},
  organization={Springer}
}

@inproceedings{subramonyam2020texsketch,
  title={Texsketch: Active diagramming through pen-and-ink annotations},
  author={Subramonyam, Hariharan and Seifert, Colleen and Shah, Priti and Adar, Eytan},
  booktitle={Proceedings of the 2020 CHI Conference on Human Factors in Computing Systems},
  pages={1--13},
  year={2020}
}

@inproceedings{siddiqui2026teaching,
  title={Teaching Spell Checkers to Teach: Pedagogical Program Synthesis for Interactive Learning},
  author={Siddiqui, Momin N and Cavez, Vincent and Rangasrinivasan, Sahana and Olszewski, Abbie and Setlur, Srirangaraj and Agrawala, Maneesh and Subramonyam, Hari},
  booktitle={Proceedings of the 31st International Conference on Intelligent User Interfaces},
  pages={1322--1339},
  year={2026}
}

@inproceedings{siddiqui2025script,
  title={Script\&Shift: A layered interface paradigm for integrating content development and rhetorical strategy with LLM writing assistants},
  author={Siddiqui, Momin N and Pea, Roy D and Subramonyam, Hari},
  booktitle={Proceedings of the 2025 CHI Conference on Human Factors in Computing Systems},
  pages={1--19},
  year={2025}
}

@article{tan2024seat,
  title={Is a seat at the table enough? Engaging teachers and students in dataset specification for ML in education},
  author={Tan, Mei and Lee, Hansol and Wang, Dakuo and Subramonyam, Hari},
  journal={Proceedings of the ACM on Human-Computer Interaction},
  volume={8},
  number={CSCW1},
  pages={1--32},
  year={2024},
  publisher={ACM New York, NY, USA}
}

@inproceedings{wang2026turning,
  title={Turning 500+ students into teachers: A semester-long study of an ai teachable agent in an undergraduate algorithms course},
  author={Wang, Chenyang and Petrie, Christopher and Stouras, Miltiadis and Ettlin, Nicolas and George, Amaury and Mejia-Domenzain, Paola and Swamy, Vinitra and K{\"a}ser, Tanja and Svensson, Ola},
  booktitle={Proceedings of the Thirteenth ACM Conference on Learning@ Scale},
  pages={350--360},
  year={2026}
}

@inproceedings{brender2026arguing,
  title={Arguing to Learn at Scale: A Semester-Long Study of an AI Arguing Agent in a Graduate Robotics Course},
  author={Brender, J{\'e}r{\^o}me and Perez, Aitor and Jermann, Patrick and Mondada, Francesco and Bumbacher, Engin Walter and Wang, Chenyang},
  booktitle={21st European Conference on Technology Enhanced Learning},
  year={2026}
}

@inproceedings{wang2026arguemate,
  title={ArgueMate: Designing an Arguing Agent with Maximised Disagreement to Support Student Peer-Argumentation Exercise},
  author={Wang, Chenyang and Forte, Filippo and Wettstein, L{\'e}ane and Dillenbourg, Pierre and Wambsganss, Thiemo},
  booktitle={Proceedings of the Extended Abstracts of the 2026 CHI Conference on Human Factors in Computing Systems},
  pages={1--9},
  year={2026}
}

@inproceedings{wang2025child,
  title={The Child-Robot Relational Norm Intervention to Promote Correct Handwriting Posture for Children},
  author={Wang, Chenyang and Tozadore, Daniel and Bruno, Barbara and Dillenbourg, Pierre},
  booktitle={2025 20th ACM/IEEE International Conference on Human-Robot Interaction (HRI)},
  pages={351--360},
  year={2025},
  organization={IEEE}
}

@inproceedings{tozadore2022game,
  title={A game-based approach for evaluating and customizing handwriting training using an autonomous social robot},
  author={Tozadore, Daniel Carnieto and Wang, Chenyang and Marchesi, Giorgia and Bruno, Barbara and Dillenbourg, Pierre},
  booktitle={2022 31st ieee international conference on robot and human interactive communication (ro-man)},
  pages={1467--1473},
  year={2022},
  organization={IEEE}
}

@inproceedings{guerdan2023ground,
  title={Ground(less) Truth: A Causal Framework for Proxy Labels in Human-Algorithm Decision-Making},
  author={Guerdan, Luke and Coston, Amanda and Wu, Zhiwei Steven and Holstein, Kenneth},
  booktitle={Proceedings of the 2023 Conference on Fairness, Accountability, and Transparency (FAccT'23)},
  year={2023}
}

@inproceedings{guerdan2023counterfactual,
  title={Counterfactual Prediction Under Outcome Measurement Error},
  author={Guerdan, Luke and Coston, Amanda and Holstein, Kenneth and Wu, Zhiwei Steven},
  booktitle={ Proceedings of the 2023 Conference on Fairness, Accountability, and Transparency (FAccT'23)},
  year={2023}
}

@article{tao2024cultural,
  title={Cultural bias and cultural alignment of large language models},
  author={Tao, Yan and Viberg, Olga and Baker, Ryan S and Kizilcec, Ren{\'e} F},
  journal={PNAS nexus},
  volume={3},
  number={9},
  pages={pgae346},
  year={2024},
  publisher={Oxford University Press US}
}

@inproceedings{tao2026teachers,
  title={Teachers' Perceived Benefits and Risks of AI Across Fifty-Five Countries: An Audit of LLM Alignment and Steerability},
  author={Tao, Yan and Viberg, Olga and Varuvel Dennison, Deepak and Wu, Zhikun and Kizilcec, Ren{\'e} F},
  booktitle={Proceedings of the Thirteenth ACM Conference on Learning@ Scale},
  pages={318--329},
  year={2026}
}

@article{varuvel2026shiksha,
  title={Shiksha Copilot: Teacher-AI Collaboration for Curating and Customizing Lesson Plans in Low-Resource Schools},
  author={Varuvel Dennison, Deepak and Ahtisham, Bakhtawar and Chourasia, Kavyansh and Arora, Nirmit and Singh, Rahul and Kizilcec, Ren{\'e} F and Nambi, Akshay and Ganu, Tanuja and Vashistha, Aditya},
  journal={Proceedings of the ACM on Human-Computer Interaction},
  volume={10},
  number={2},
  pages={1--47},
  year={2026},
  publisher={ACM New York, NY}
}
\bibliographystyle{ACM-Reference-Format}
\end{document}